\documentclass[10pt]{article}
\PassOptionsToPackage{authoryear,round}{natbib}
\usepackage[preprint]{neurips_2026}
\usepackage[T1]{fontenc}
\usepackage{amsmath,amssymb,microtype}
\usepackage{tikz,listings,caption}
\usepackage{float}
\usetikzlibrary{arrows.meta,positioning,calc}
\usepackage[colorlinks=true,citecolor=blue!55!black,urlcolor=blue!55!black,linkcolor=blue!55!black]{hyperref}
\definecolor{mlblue}{HTML}{DCEAF7}
\definecolor{repogold}{HTML}{FBE8BD}
\definecolor{appgreen}{HTML}{DDEEDF}
\definecolor{ink}{HTML}{243447}
\title{Formalizing fundamentals of econometrics in Lean}
\author{James Brand \And Paul Goldsmith-Pinkham\\Yale University \And Apoorva Lal\\OpenAI}
\date{September 7, 2026}
\begin{document}
\raggedbottom
\maketitle
\begin{abstract}
\textsc{MetricsLib} is a Lean 4 library of econometric results, developed while
formalizing results from Chapters 2--13 of Bruce Hansen's \textit{Econometrics}. It includes
the Frisch--Waugh--Lovell theorem, central limit theorems, and consistency and
inference results for generalized method of moments estimators. Research
applications formalize the contamination-bias decomposition of
\citet{goldsmithpinkham2024}, the ranking reversal condition of
\citet{lal2024}, and the identification characterization of
\citet{navjeevan2026}. The development also records cases where printed
theorems require additional assumptions or corrected conclusions.
\end{abstract}

\section{Introduction}

Lean 4 \citep{demoura2021} offers a powerful toolkit for formalizing
and verifying mathematical proofs, and its potential and prominence have
been supercharged by the growing mathematical capabilities of LLMs.
However, adoption of Lean in the econometrics literature has been slow,
in part because there is a gap between the fundamental results in
standard Lean libraries  and the toolkit used by most econometricians.
\textsc{mathlib} \citep{mathlib2020}, the largest such library, offers
a huge array of results covering measure theory, algebra, number
theory, and econometrics-adjacent fields like probability and
statistics. However, many results are not immediately conducive to use
in econometrics research.

This note introduces a new repository of results,
\href{https://github.com/mostlyharmfuleconometrics/lean-hansen-econometrics}{lean-hansen-econometrics},
which is organized as a chapter-by-chapter Lean formalization of much
of Bruce Hansen's \textit{Econometrics} \citep{hansen2022}, and a
re-usable Lean library called \textsc{metricslib} making use of these
results. Linking our proofs to a standard textbook in the field serves
both as an organizing structure and, we hope, as a way of making
results more accessible to academic economists for whom Lean is
unfamiliar. To date, our formalization includes many commonly used
linear algebra results, properties of ordinary least squares and
instrumental variables regressions, vector-valued central limit
theorems, the delta method, bootstrapped standard errors, and other
foundational tools for econometric analysis.

We intend for this to be a workhorse library of core results in
econometrics that can be used to formalize recent and future research
in econometrics, statistics, and adjacent disciplines. Our companion
\href{https://mostlyharmfuleconometrics.github.io/lean-hansen-econometrics/}{project
website} links textbook theorems to our Lean declarations and their
dependencies, along with proof explanations. Our hope is that this
provides an entry point for economists and coding agents seeking to
understand, locate, and reuse our formal results.

The rest of this paper proceeds as follows. We first situate the
library in the related literature. Section~\ref{sec:repo} describes
its coverage and reusable interfaces. Section~\ref{sec:workflow}
discusses construction with coding agents, theorem auditing, and how
readers can use the library and its documentation.
Section~\ref{sec:applications} presents three research applications, and
Section~\ref{sec:conclusion} outlines conclusions and future work.

\subsection{Related work}

\citet{mathlib2020} contains a deep set of core mathematical results
including measure theory, topology, abstract algebra and number
theory. However, we found this standard library surprisingly lacking
in definitions and results necessary to formalize econometrics at the
level at which most econometricians are familiar with the proofs. Conditional expectations in
\textsc{mathlib}, as perhaps the simplest example, are specified at
the level of sigma algebras. However, most applied econometrics work
is conducted at the level of random variables. Similarly,
\textsc{mathlib} contains a central limit theorem for a scalar but not
one that can be immediately applied to vectors.

Other recent projects have also applied agent-assisted formalization
to textbooks, including the ATLAS library \citep{rammal2026atlas} and
M2F \citep{wang2026m2f}, each of which prove hundreds of results from
multiple textbooks and include over a hundred thousand lines of Lean
code. There have also been some attempts to develop Lean libraries
relevant to economics research. \citet{garg2026} and \citet{bei2026},
for example, each introduce a library called \textsc{EconCSLib}, both
of which offer a set of definitions and tools for proving results in
economic theory (e.g., mechanism design and general game theory). More
narrowly, \citet{lyu2026} formalize a small handful of fixed-point
theorems useful in game theory and other economic modeling.

The most relevant work to \textsc{metricslib} is
\citet{tan2026causalsmith}, who prove thousands of results in
econometrics including some relevant to recent advances like Double
Machine Learning \citep{chernozhukov2017dml, chernozhukov2018dml}.
Although there is significant overlap in the set of results we prove,
our emphasis is on organizing results by popular textbook chapters and
intended to aid the ability of humans to read and trace each lean
statement to its source.

\section{The MetricsLib econometrics library}\label{sec:repo}

\subsection{Building, checking, and using the library}\label{sec:workflow}

Our repository contains nearly 315,000 lines of Lean code and was
predominantly generated by coding agents such as Codex and Claude Code
with supervision and review by the authors. In this section we briefly
describe what we learned from the development process.

\paragraph{Textbook Theorem Auditing}

In the process of formalizing these textbook results, our LLMs
identified several cases where the printed result needed correction of
some form. While all such examples were minor (e.g., missing
assumptions or typos), receiving such objections from the proof agents
served as a mild but encouraging check on our workflow. For a sense of
the type of issues that were raised, one LLM noted that Theorem 13.5,
which states that efficient GMM \textit{strictly} minimizes asymptotic
variance whenever the weight matrix differs from the inverse of the
population covariance matrix of the moments, is slightly too strong, as in some GMM
objectives the weight matrix can be modified nontrivially without
modifying the resulting estimator. The LLM thus declined to prove this
result as stated in the textbook. An agent also highlighted that
Theorem 11.6, which concerns the asymptotic variance for seemingly
unrelated regressions (SUR), includes a typo (missing a star on one
term) which makes the theorem as stated imply that SUR estimators have
the same asymptotic variance as OLS in general.

\paragraph{Pitfalls of AI-assisted formalization.}

Although the examples above were encouraging signals that LLMs would
refuse to prove incorrect textbook results, we also found that LLMs
were often willing to take substantial shortcuts to prove theorems
even when persistently asked to maintain alignment with the
assumptions and results in \textit{Econometrics}. One issue we
highlight is the willingness, or tendency, of LLMs to produce Lean
results entirely from scratch, without linking to existing results. As
code bases grow and more complex results are formalized, building on
verified foundations will be key to keeping humans "in the loop" of
the formalization process. We found that enforcing norms around re-use
of results required both explicit requirements in our agent
instructions and consistent monitoring during the development of new
proofs.

Most perniciously, many of our more complex theorems were first proved
only after the LLM modified the assumptions used to weaken the theorem
substantially. Figure~\ref{fig:pitfalls} shows two examples from old
commits in our repository: an early version of a theorem claiming
consistency of two-stage least squares assumed consistency inside the
Lean theorem itself, and a similar issue arose in an early attempt to
prove that SUR is at least as efficient as OLS asymptotically.
The left column shows the trivial
proofs initially proposed by the agents, and the right column shows
corrected Lean statements. Upon inspection side by side, it may be
obvious to readers that the initial theorems are insufficient.
However, given the scale of agent-assisted Lean repositories and
proofs, it is easy for these issues to be lost. Anecdotally, we found
that consistently asking agents to review their own work and that of
other agents, along with the standards enforced by our
agents' instructions, was critical to catch and correct these issues.

\begin{figure}[H]
\centering
\begin{minipage}[t]{0.48\textwidth}
\vspace{0pt}
\begin{lstlisting}[basicstyle=\ttfamily\fontsize{7}{9}\selectfont,frame=single,rulecolor=\color{ink!30},framesep=5pt,backgroundcolor=\color{repogold!35}]
structure IVConsistencyAssumption
    (betahat ...) (beta ...) : Prop where
  consistent : TendstoInMeasure mu
    betahat atTop (fun _ => beta)

theorem tsls_consistent
    (h : IVConsistencyAssumption
           betahat beta) :
    TendstoInMeasure mu betahat
      atTop (fun _ => beta) :=
  h.consistent
\end{lstlisting}
\small\textbf{(a) Weakened Theorem 12.1}
\end{minipage}\hfill
\begin{minipage}[t]{0.48\textwidth}
\vspace{0pt}
\begin{lstlisting}[basicstyle=\ttfamily\fontsize{7}{9}\selectfont,frame=single,rulecolor=\color{ink!30},framesep=5pt,backgroundcolor=\color{mlblue!35}]
theorem tsls_consistent
    (h : TwoSLSConditions
           mu Z X e Y beta) :
    TendstoInMeasure mu
      (fun t w => twoSLSBetaOrZero
        (fun i : Fin t => Z i.val w)
        (fun i : Fin t => X i.val w)
        (fun i : Fin t => Y i.val w))
      atTop (fun _ => beta)
\end{lstlisting}
\small\textbf{(b) Corrected Theorem 12.1}
\end{minipage}

\bigskip

\begin{minipage}[t]{0.48\textwidth}
\vspace{0pt}
\begin{lstlisting}[basicstyle=\ttfamily\fontsize{7}{9}\selectfont,frame=single,rulecolor=\color{ink!30},framesep=5pt,backgroundcolor=\color{repogold!35}]
theorem sur_efficiency
    (Vsur Vols : Matrix k k Real)
    (h : (Vols - Vsur).PosSemidef) :
    (Vols - Vsur).PosSemidef :=
  h
\end{lstlisting}
\small\textbf{(c) Weakened Theorem 11.5}
\end{minipage}\hfill
\begin{minipage}[t]{0.48\textwidth}
\vspace{0pt}
\begin{lstlisting}[basicstyle=\ttfamily\fontsize{7}{9}\selectfont,frame=single,rulecolor=\color{ink!30},framesep=5pt,backgroundcolor=\color{mlblue!35}]
theorem sur_efficiency
    (h72 : SystemAssumption72PrimitiveRow
             mu X e)
    (hhom : MatrixSystemConditionalHomoskedasticity
              mu Z X e Sigma)
    (hSigma : Sigma.PosSemidef)
    (hunit : IsUnit Sigma.det) :
    (systemAsymptoticVariance
        (systemPopulationGram mu X)
        (systemPopulationMiddle mu
          (fun w => X 0 w) Sigma) -
      surAsymptoticVariance
        (mu[fun w =>
          systemMiddleTerm (X 0 w)
            SigmaInv])).PosSemidef
\end{lstlisting}
\small\textbf{(d) Corrected Theorem 11.5}
\end{minipage}

\bigskip

\caption{Outlines of real examples of agents introducing theorem claims as assumptions to shorten proofs, alongside corrected Lean statements. Some details are omitted from the Lean to save space.}
\label{fig:pitfalls}
\end{figure}

\subsection{Coverage and Accessibility}

MetricsLib now contains substantial (and in our view, functionally complete) formalizations of chapters 2--13 of \textit{Econometrics}, covering conditional expectations, linear projection, least-squares algebra, finite-sample regression, large-sample asymptotics, OLS inference, hypothesis testing, bootstrap methods, instrumental variables, and Generalized Method of Moments. This is a substantial share of material covered in the first-year PhD sequence and comprises many of the basic building blocks for econometrics research.

\begin{figure}[htbp]
\centering
\begingroup
\definecolor{gmmMathlib}{HTML}{E0E5EA}
\definecolor{gmmShared}{HTML}{F4F4F4}
\definecolor{gmmSix}{HTML}{F7E6BD}
\definecolor{gmmSeven}{HTML}{DDEAF7}
\definecolor{gmmTwelve}{HTML}{E9DFF2}
\definecolor{gmmThirteen}{HTML}{DDEEDF}
\begin{tikzpicture}[
 box/.style={draw=ink!45,rounded corners=2pt,align=center,
 text width=3.45cm,minimum height=1.05cm,inner sep=6pt,
 font=\footnotesize,execute at begin node={\hyphenpenalty=10000\exhyphenpenalty=10000}},
 ml/.style={box,fill=gmmMathlib},shared/.style={box,fill=gmmShared},
 six/.style={box,fill=gmmSix},seven/.style={box,fill=gmmSeven},
 twelve/.style={box,fill=gmmTwelve},current/.style={box,fill=gmmThirteen},
 flow/.style={-{Latex[length=1.8mm,width=1.2mm]},line width=.6pt,draw=ink!70}]
\node[ml] (clt) at (-4.1,0) {Scalar central limit theorem\\and L\'evy continuity};
\node[ml] (slln) at (0,0) {Strong law of large numbers};
\node[ml] (maps) at (4.1,0) {Continuous mapping, matrix algebra, and normal distributions};

\node[shared,minimum height=1.4cm] (cw) at (-4.1,-1.8)
 {From scalar to vector limits};
\node[six,minimum height=1.4cm] (wlln) at (0,-1.8)
 {Chapter 6\\Weak law of large numbers};
\node[shared,minimum height=1.4cm] (tools) at (4.1,-1.8)
 {Limits of matrix inverses and transformations of normal vectors};

\node[seven] (gram) at (0,-3.55)
 {Chapter 7\\Sample second moments converge};

\node[seven,minimum height=1.25cm] (score) at (-4.1,-5.3)
 {Chapter 7\\Instrument--error averages have a normal limit};
\node[twelve,minimum height=1.25cm] (moments) at (0,-5.3)
 {Chapter 12\\Sample instrument--regressor cross-products converge};
\node[twelve,minimum height=1.25cm] (slutsky) at (4.1,-5.3)
 {Chapter 12\\Slutsky for a matrix times a vector};

\node[current,text width=11.65cm,minimum height=1.5cm] (assembly) at (0,-7.7)
 {Chapter 13\\Approximate GMM estimation error by a linear transformation with a normal limit};
\node[current,text width=11.65cm,minimum height=1.0cm] (end) at (0,-9.5)
 {Theorem 13.3: GMM is asymptotically normal};

\draw[flow] (clt)--(cw);
\draw[flow] (cw)--(score);
\draw[flow] (slln)--(wlln);
\draw[flow] (wlln)--(gram);
\draw[flow] (gram)--(moments);
\draw[flow] (maps)--(tools);
\draw[flow] (maps.east)--++(.27,0) |- (slutsky.east);
\draw[flow] (tools.west)--++(-.11,0)--++(0,-4.75)
 --(2.55,-6.55)--([xshift=2.55cm]assembly.north);
\draw[flow] (score.south)--(assembly.north -| score.south);
\draw[flow] (moments.south)--(assembly.north);
\draw[flow] (slutsky.south)--(assembly.north -| slutsky.south);
\draw[flow] (assembly)--node[right,font=\footnotesize,fill=white,inner sep=2pt]
 {Slutsky} (end);
\node[font=\scriptsize,below=5mm of end.south,anchor=north]
 {\colorbox{gmmMathlib}{Mathlib}\quad\colorbox{gmmShared}{Shared helpers}\quad
 \colorbox{gmmSix}{Ch.\ 6}\quad\colorbox{gmmSeven}{Ch.\ 7}\quad
 \colorbox{gmmTwelve}{Ch.\ 12}\quad\colorbox{gmmThirteen}{Ch.\ 13}};
\end{tikzpicture}
\endgroup
\caption{Selected dependencies of GMM asymptotic normality. The estimation-error argument also uses a shared lemma showing that the sample matrix is invertible with probability approaching one. Consistency of the weight matrix for a positive-definite limit, together with moment, rank, and measurability conditions, remains assumed. Arrows denote proof-dependency paths; colors represent chapter results from \textsc{Mathlib} and shared helpers in the inspected revision.}
\label{fig:gmm-dependencies}
\end{figure}
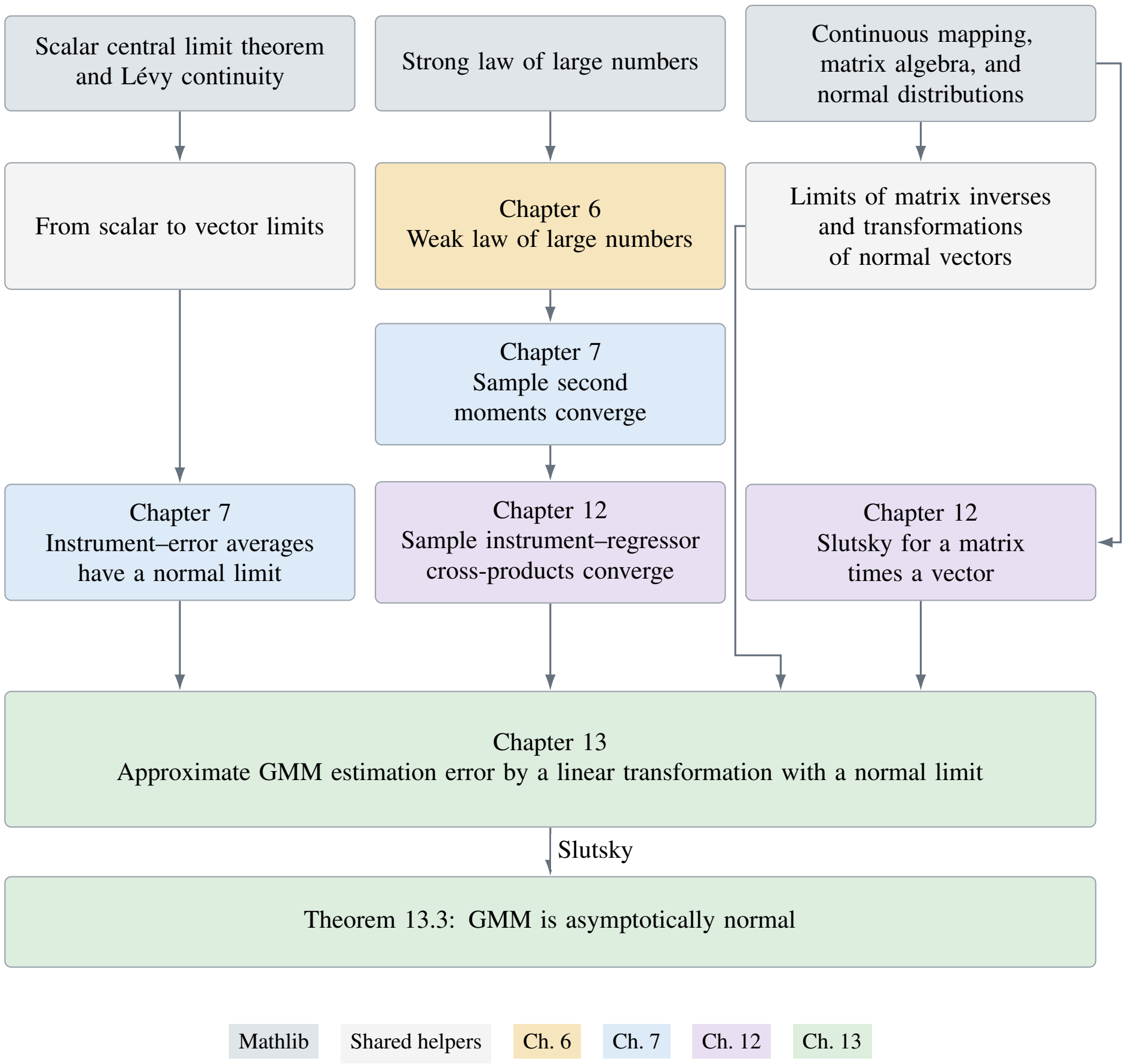

To make our formalizations more accessible, our
\href{https://mostlyharmfuleconometrics.github.io/lean-hansen-econometrics/}{project
website} provides a result explorer connecting textbook mathematics to
named Lean endpoints, together with dependency views, a Lean crash
course, and AI-generated proof explanations. A reader or coding agent
can start from a familiar result, inspect its exact assumptions and
imports, and follow the links to the source before using it in a new
proof. This allows users to use and build upon our library with
minimal re-formalization of results. Figure~\ref{fig:clt} illustrates
how results build on each other and on existing libraries;
\textsc{mathlib} contains fundamentals necessary for statistics and
probability, and includes a central limit theorem (CLT) for scalars,
but appears to lack the vector-valued CLT which is required for many
analyses of asymptotic distributions in econometrics. Our library
builds on \textsc{mathlib} as a starting point, then builds results
necessary to derive the vector-valued CLT (e.g., Cramer-Wold), then
combines them into the desired theorem.\footnote{The \textsc{mathlib}
environment is in constant development, and we introduced Cramer-Wold
into our repository before it existed in \textsc{mathlib}.} Similarly,
Figure~\ref{fig:gmm-dependencies} traces the reuse of earlier theorems
in our Lean proof of the asymptotic normality of linear GMM (Hansen's
Theorem 13.3). Its proof reuses results from \textsc{mathlib}, generic
helpers in our repository, as well as results from Chapters 6, 7, and
12.

\begin{figure}[H]
\centering
\begin{tikzpicture}[
 box/.style={draw=ink!55,rounded corners=2pt,align=center,
 text width=3.05cm,minimum height=.8cm,inner sep=5pt,font=\small},
 ml/.style={box,fill=mlblue},metrics/.style={box,fill=repogold},
 app/.style={box,fill=appgreen},
 flow/.style={-{Latex[length=1.7mm,width=1.2mm]},line width=.55pt,
 draw=ink!75,rounded corners=3pt}]

\node[ml,text width=10.7cm] (base) at (0,0) {Probability, integration, and finite-dimensional linear algebra};
\node[ml] (scalar) at (-3.8,-1.5) {Scalar central limit theorem};
\node[ml] (levy) at (0,-1.5) {L\'evy convergence};
\node[ml] (gauss) at (3.8,-1.5) {Multivariate Gaussian laws};
\node[metrics] (cov) at (-3.8,-3) {Covariance and projection variance identities};
\node[metrics] (cw) at (0,-3) {Cram\'er--Wold};
\node[metrics] (law) at (3.8,-3) {Gaussian projection law};
\node[metrics] (proj) at (-3.8,-4.65) {Scalar CLT for each linear combination};
\node[metrics,text width=10.7cm] (end) at (0,-6.3) {Multivariate CLT};
\draw[flow] (base.south -| scalar.north)--(scalar.north);
\draw[flow] (base.south)--(levy.north);
\draw[flow] (base.south -| gauss.north)--(gauss.north);
\draw[flow] (levy.south)--(cw.north);
\draw[flow] (gauss.south)--(law.north);
\draw[flow] (base.west)--++(-.35,0) |- (cov.west);
\draw[flow] (scalar.south) -- ++(0,-.23) -| ([xshift=8pt]cov.east) |- (proj.east);
\draw[flow] (cov.south)--(proj.north);
\draw[flow] (proj.south)--(end.north -| proj.south);
\draw[flow] (cw.south)--(end.north);
\draw[flow] (law.south)--(end.north -| law.south);

\node[font=\footnotesize,anchor=north] at (0,-7) {\colorbox{mlblue}{Mathlib}\quad\colorbox{repogold}{Hansen / MetricsLib}};
\end{tikzpicture}
\caption{Selected dependencies of the multivariate CLT for iid vectors with finite second moments. Arrows may pass through intermediate lemmas; colors identify the implementations used in this proof.}
\label{fig:clt}
\end{figure}
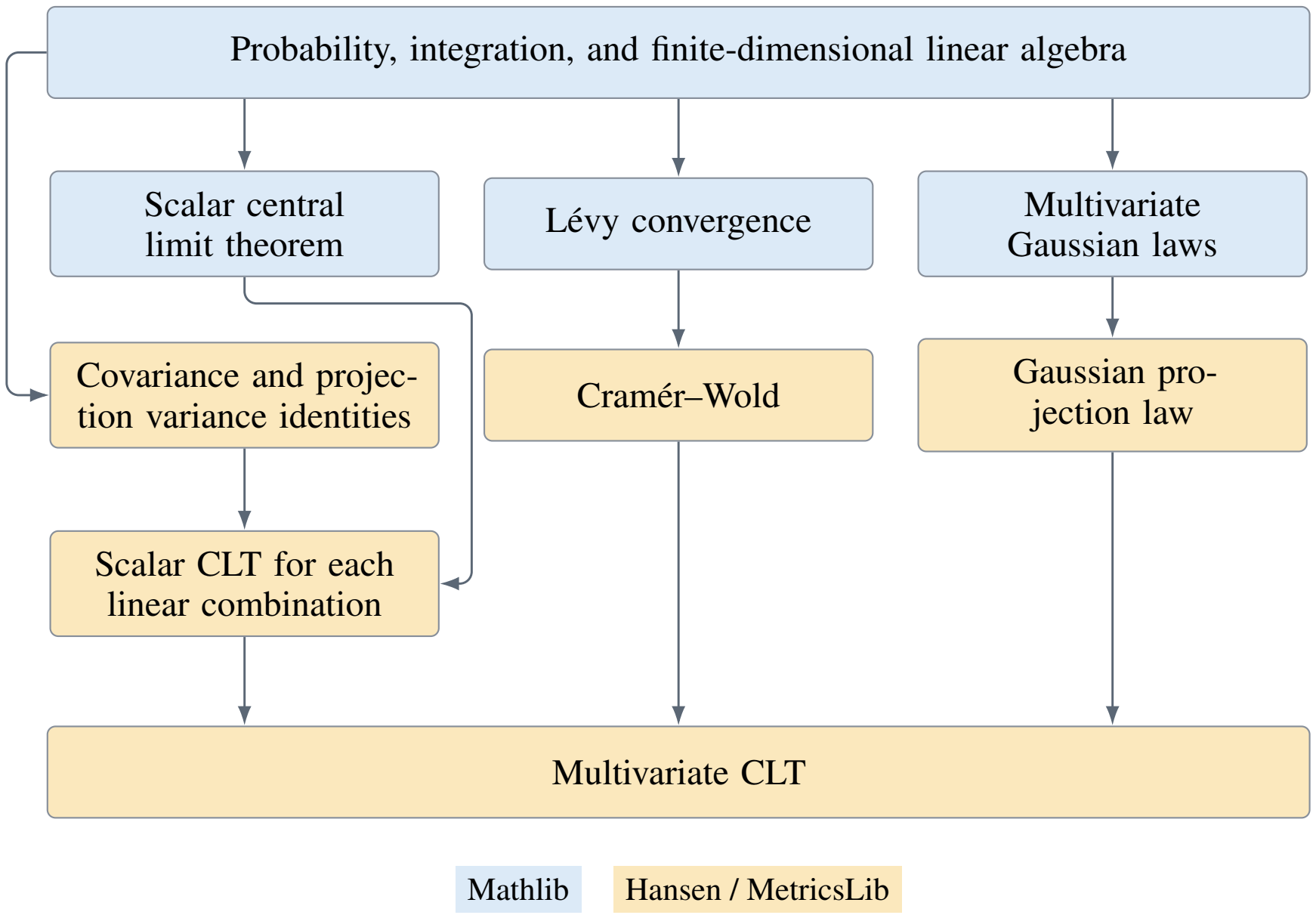

\section{Applications}\label{sec:applications}
\label{sec:reuse}
To demonstrate the use of our library, we have begun a separate
\href{https://github.com/mostlyharmfuleconometrics/applications}{applications
repository} which applies \textsc{metricslib} to prove results from
recent research papers. We demonstrate with three examples here:
first, two results from \citet{goldsmithpinkham2024} and
\citet{lal2024} related to the causal interpretation of
multiple-treatment regression coefficients, and then an identification
theorem for instrumental-variable models from \citet{navjeevan2026}.

\subsection{Contamination bias in multiple-treatment regressions}

Our first application is Proposition 1 of
\citet{goldsmithpinkham2024}. Let $D\in\{0,1,\ldots,K\}$ denote
mutually exclusive treatments, with $0$ the control, and let $W$
denote covariates. Write $\tau_j(W)=E[Y(j)-Y(0)\mid W]$ for the
conditional effect of treatment $j$, and let $\beta_j$ be its
coefficient in the population regression of the observed outcome on
treatment indicators and controls drawn from a space $\mathcal G$ of
functions of $W$.

Under the result's moment, conditional mean independence, and
nonsingularity assumptions, and provided the controls span either all
treatment propensities or the baseline conditional mean, there are
weights $\lambda_{j\ell}(W)$ such that

\begin{equation}\label{eq:contamination}
\beta_j=
\underbrace{E[\lambda_{jj}(W)\tau_j(W)]}_{\text{own-treatment effect}}
+\underbrace{\sum_{\ell\ne j}E[\lambda_{j\ell}(W)\tau_\ell(W)]}_{\text{contamination from other treatments}}.
\end{equation}
The own-treatment weights average to one, while each other treatment's weights average to zero:
\[
E[\lambda_{jj}(W)]=1,\qquad E[\lambda_{j\ell}(W)]=0\quad(\ell\ne j).
\]

The weights are constructed from the residualized treatment indicators
(a full definition is given in the proposition). When the controls
span all treatment propensities,
the own-treatment weights are also nonnegative.  When there are
heterogeneous effects across covariate groups $W$, the contamination
terms are generically non-zero despite the weights $\lambda$ averaging
to zero.

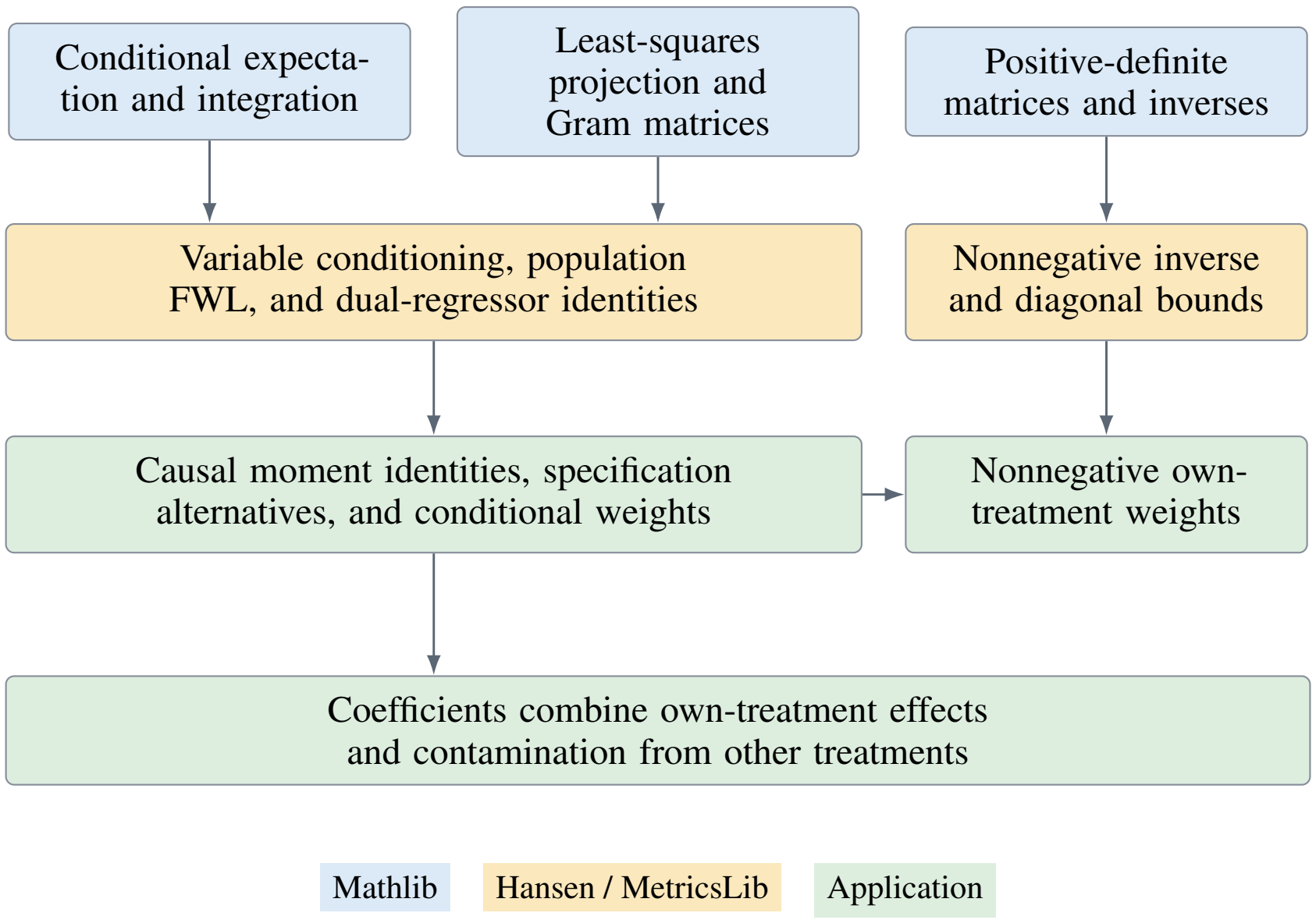
\begin{figure}[H]
\centering
\begin{tikzpicture}[
 box/.style={draw=ink!55,rounded corners=2pt,align=center,
 text width=3.05cm,minimum height=.8cm,inner sep=5pt,font=\small},
 ml/.style={box,fill=mlblue},metrics/.style={box,fill=repogold},
 app/.style={box,fill=appgreen},
 flow/.style={-{Latex[length=1.7mm,width=1.2mm]},line width=.55pt,
 draw=ink!75,rounded corners=3pt}]

\node[ml] (ce) at (-3.8,0) {Conditional expectation and integration};
\node[ml] (hilbert) at (0,0) {Least-squares projection and Gram matrices};
\node[ml] (matrix) at (3.8,0) {Positive-definite matrices and inverses};
\node[metrics,text width=6.9cm] (shared) at (-1.9,-1.7) {Variable conditioning, population FWL, and dual-regressor identities};
\node[metrics] (inverse) at (3.8,-1.7) {Nonnegative inverse and diagonal bounds};
\node[app,text width=6.9cm] (moments) at (-1.9,-3.5) {Causal moment identities, specification alternatives, and conditional weights};
\node[app] (sign) at (3.8,-3.5) {Nonnegative own-treatment weights};
\node[app,text width=10.7cm] (end) at (0,-5.5) {
Coefficients combine own-treatment effects and contamination from other treatments};
\draw[flow] (ce.south)--(shared.north -| ce.south);
\draw[flow] (hilbert.south)--(shared.north -| hilbert.south);
\draw[flow] (matrix.south)--(inverse.north);
\draw[flow] (shared.south)--(moments.north);
\draw[flow] (inverse.south)--(sign.north);
\draw[flow] (moments.east)--(sign.west);
\draw[flow] (moments.south)--(end.north -| moments.south);

\node[font=\footnotesize,anchor=north] at (0,-6.5) {\colorbox{mlblue}{Mathlib}\quad\colorbox{repogold}{Hansen / MetricsLib}\quad\colorbox{appgreen}{Application}};
\end{tikzpicture}
\caption{Dependencies of the contamination-bias decomposition in \citet{goldsmithpinkham2024}. Correctly specified propensities imply nonnegative own-treatment weights. The decomposition also holds under correct baseline-mean specification.}
\label{fig:contamination-path}
\end{figure}

The proof uses population Frisch-Waugh-Lovell and dual-regressor
identities to derive the coefficient from the least-squares problem
(Figure~\ref{fig:contamination-path}). It then establishes the causal
moment identities and weight decomposition. Own-weight nonnegativity
under correct propensity specification comes from matrix inverse
bounds. The Lean results are
\texttt{coefficient\_eq\_own\_add\_contamination},
\texttt{weight\_mean}, and \texttt{weight\_self\_nonneg}. Finite-cell
specializations recover the earlier weighting identities and the
one-arm result of \citet{angrist1998}.

\subsection{Lal: a finite-cell ranking decomposition}

\citet{lal2024} asks whether ranking treatments by their regression
coefficients gives the same ordering as ranking them by their average
effects. We compare each treatment with the same control arm in a
separate population regression with indicators for the covariate
cells. Write $m_x$ for the share of the original population in cell
$x$, $\tau_r(x)$ for the effect of treatment $r$ in that cell, and
$\gamma_r(x)$ for its normalized regression weight. The average effect
and the regression coefficient are

\[
A_r=\sum_x m_x\tau_r(x),\qquad B_r=\sum_x m_x\gamma_r(x)\tau_r(x).
\]
Let $R_r=\sum_x m_x[\gamma_r(x)-1]\tau_r(x)$ denote the reweighting
term. The proved result is
\begin{equation}
\underbrace{B_j-B_k}_{\text{weighted gap}}
=\underbrace{A_j-A_k}_{\text{unweighted gap}}
+\underbrace{R_j-R_k}_{\text{difference in reweighting terms}}.
\end{equation}

If $A_j>A_k$, the regression coefficients reverse the ranking exactly
when $R_k-R_j>A_j-A_k$. Each arm's weights have mean one in the
original population, so $R_r$ is the covariance between its weight and
its treatment effect across cells.

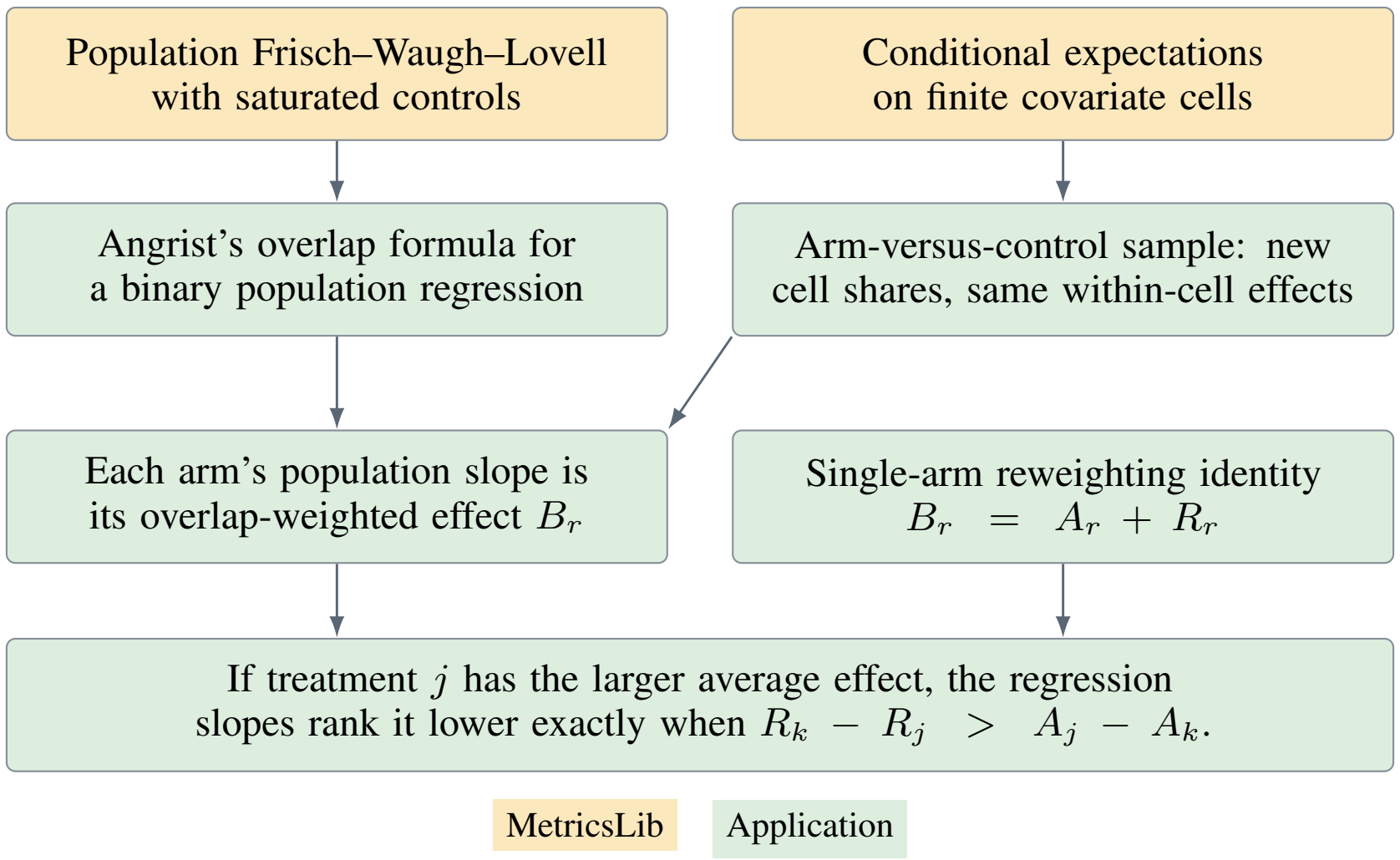
\begin{figure}[H]
\centering
\begin{tikzpicture}[
 box/.style={draw=ink!55,rounded corners=2pt,align=center,text width=4.95cm,
             minimum height=1.05cm,inner sep=4pt,font=\small},
 app/.style={box,fill=appgreen},metrics/.style={box,fill=repogold},
 flow/.style={-{Latex[length=1.7mm,width=1.2mm]},line width=.55pt,draw=ink!75}]

\node[metrics] (fwl) at (0,0)
  {Population Frisch--Waugh--Lovell\\with saturated controls};
\node[metrics] (ce) at (5.75,0)
  {Conditional expectations\\on finite covariate cells};
\node[app] (binary) at (0,-1.55)
  {Angrist's overlap formula for a binary population regression};
\node[app] (pair) at (5.75,-1.55)
  {Arm-versus-control sample: new cell shares, same within-cell effects};
\node[app] (slope) at (0,-3.35)
  {Each arm's population slope is its overlap-weighted effect $B_r$};
\node[app] (identity) at (5.75,-3.35)
  {Single-arm reweighting identity\\ $B_r=A_r+R_r$};
\node[app,text width=10.7cm] (ranking) at (2.875,-5.0)
  {If treatment $j$ has the larger average effect, the regression slopes rank it lower
   exactly when $R_k-R_j>A_j-A_k$.};

\draw[flow] (fwl) -- (binary);
\draw[flow] (ce) -- (pair);
\draw[flow] (binary) -- (slope);
\draw[flow] (pair.south west) -- (slope.north east);
\draw[flow] (slope.south) -- (ranking.north -| slope.south);
\draw[flow] (identity.south) -- (ranking.north -| identity.south);

\node[font=\footnotesize] at (2.875,-5.98)
  {\colorbox{repogold}{MetricsLib}\quad\colorbox{appgreen}{Application}};
\end{tikzpicture}
\caption{Proof dependencies for the finite-cell ranking result in \citet{lal2024}.
Both regressions use the same control arm, and both average treatment effects refer
to the original population.}
\label{fig:lal-path}
\end{figure}

Figure~\ref{fig:lal-path} illustrates the derivation of the
reweighting term. Restricting the sample to arm $k$ and control
changes the share of observations in each cell. Under conditional mean
independence given the covariates, the treatment effect within each
cell represented in the comparison stays the same. For
square-integrable potential outcomes and positive aggregate overlap,
we use \textsc{MetricsLib}'s population Frisch--Waugh--Lovell theorem
and Angrist's binary regression formula to identify the slope. If
$p_0(x)$ and $p_k(x)$ are the probabilities of control and arm $k$ in
the original cell, its weight is proportional to $m_x
p_0(x)p_k(x)/[p_0(x)+p_k(x)]$ when the denominator is positive. A cell
missing either arm receives zero weight.

\subsection{Identification in instrumental-variable models}

\citet{navjeevan2026} characterize when observed data identify an
average involving latent potential outcomes and response types. Let
$O=(Y,T,Z,X)$ denote the observables, $P$ their joint distribution,
and $U=(Y^*,T^*,X)$ the potential outcomes, response type, and covariates.
$E[\ell(U)]$ is identified when it
has the same value under every admissible latent model consistent with
$P$.

For an integrable function $f(O)$, define the conditional-expectation operator
\[
\Upsilon f=E[f(O)\mid U].
\]
The model's restrictions make this operator common across the admissible latent models. Under the assumptions of \citet[][Theorem 4.1]{navjeevan2026} ,
\begin{equation}\label{eq:nps-identification}
E[\ell(U)]\text{ is identified}
\quad\Longleftrightarrow\quad
\ell\in\overline{\operatorname{range}(\Upsilon)}^{\,\tau}.
\end{equation}

Here $\operatorname{range}(\Upsilon)=\{\Upsilon f:f\in L^1(P)\}$, and
closure is taken in the weak topology specified in their theorem. Thus
identification is equivalent to approximation of the latent target
function by conditional expectations of observable functions, in that
topology.

\begin{figure}[htbp]
\centering
\begin{tikzpicture}[
 box/.style={draw=ink!55,rounded corners=2pt,align=center,
 text width=3.05cm,minimum height=.8cm,inner sep=5pt,font=\small},
 ml/.style={box,fill=mlblue},metrics/.style={box,fill=repogold},
 app/.style={box,fill=appgreen},
 flow/.style={-{Latex[length=1.7mm,width=1.2mm]},line width=.55pt,
 draw=ink!75,rounded corners=3pt}]

\node[ml,text width=4.6cm] (ce) at (-2.9,0) {Conditional probability, kernels, and integration};
\node[ml,text width=4.6cm] (fa) at (2.9,0) {Banach spaces, weak duality, and Hahn--Banach separation};
\node[metrics,text width=4.6cm] (iface) at (-2.9,-1.6) {Conditioning on random variables};
\node[app,text width=4.6cm] (sep) at (2.9,-1.6) {Separation from a subspace's weak closure};
\node[app,text width=10.4cm] (common) at (0,-3.35) {Represent observable information using conditional expectations};
\node[app,text width=4.6cm] (suff) at (-2.9,-5.2) {Closure implies equality of the parameter across admissible laws};
\node[app,text width=4.6cm] (perturb) at (2.9,-5.2) {Interior density and conditional charges give admissible perturbations};
\node[app,text width=4.6cm] (nec) at (2.9,-6.85) {Failure of closure yields observationally equivalent laws with different parameters};
\node[app,text width=10.4cm] (end) at (0,-8.65) {Identification is equivalent to membership in the closure of the conditional-expectation operator range};
\draw[flow] (ce.south)--(iface.north);
\draw[flow] (fa.south)--(sep.north);
\draw[flow] (iface.south)--(common.north -| iface.south);
\draw[flow] (sep.south)--(common.north -| sep.south);
\draw[flow] (common.south -| suff.north)--(suff.north);
\draw[flow] (common.south -| perturb.north)--(perturb.north);
\draw[flow] (perturb.south)--(nec.north);
\draw[flow] (suff.south)--(end.north -| suff.south);
\draw[flow] (nec.south)--(end.north -| nec.south);

\node[font=\footnotesize,anchor=north] at (0,-9.4) {\colorbox{mlblue}{Mathlib}\quad\colorbox{repogold}{Hansen / MetricsLib}\quad\colorbox{appgreen}{Application}};
\end{tikzpicture}
\caption{Dependencies of the identification characterization in \citet{navjeevan2026}. The application adapts separation to its weak topology and constructs observationally equivalent perturbations. The operator identity enters both proof directions.}
\label{fig:nps-path}
\end{figure}
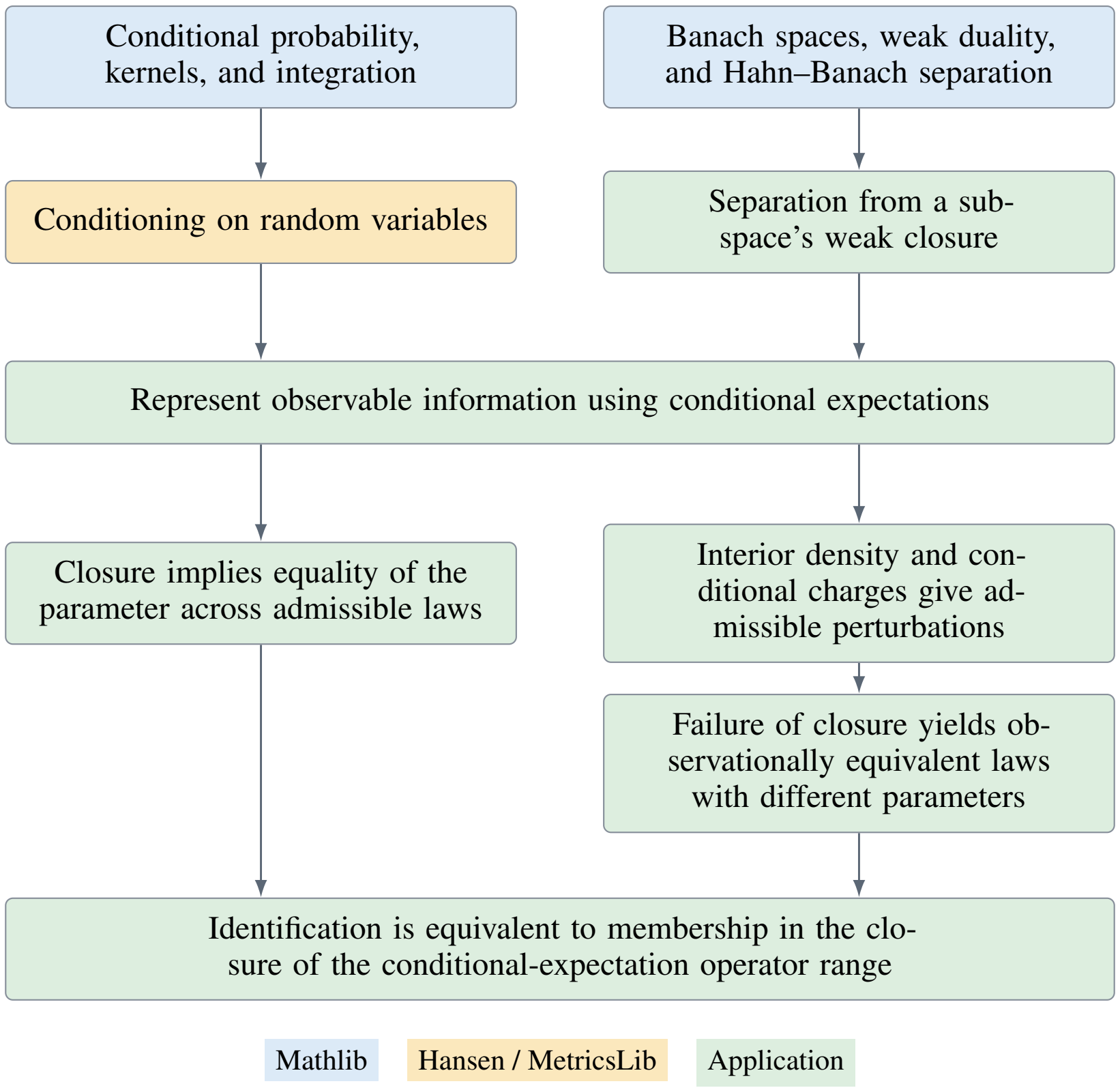

Conditional expectation and integration identities establish sufficiency
(Figure~\ref{fig:nps-path}). For necessity, separation produces a functional
detecting failure of closure. A perturbation argument then constructs
observationally equivalent laws with different parameter values. The proof uses
\textsc{Mathlib}'s measure-theoretic and functional-analytic results and \textsc{MetricsLib}'s
variable-conditioning definitions. The application defines the admissible laws
and score topology and proves the required perturbation results.
The Lean theorem \texttt{theorem41} combines both directions. The formalization
covers this characterization and its supporting results; the paper's estimation
theory remains outside its scope.

\section{Conclusion}\label{sec:conclusion}

MetricsLib brings standard econometric tools into Lean in a centralized place, reducing the need for econometrics researchers to build these fundamentals for each project. By structuring our Lean results to match Hansen's textbook, we benefit from the textbook's structure, with a standardized mathematical notation throughout and a source of truth that our reviewing agents could compare against the repository's Lean code. Our intended workflow for projects building on this repository follows the examples from Section \ref{sec:applications}. Our three applied results in this section are much closer to the frontier of econometrics research than the textbook chapters we have formalized, but all make use of fundamentals from both \textsc{Mathlib} and \textsc{MetricsLib} as part of their core proofs.

The process of formalization itself also generated some important findings. First, our agents were too willing to recreate results from scratch. This bolstered our sense of the need for a repository like this, both to increase confidence in the correctness of the underlying theorems and proofs and to reduce effort duplication. Second, we found that even frontier LLMs were often quick to weaken a theorem or add an assumption in order to finish a proof. Having agents repeatedly review each other's work in fresh sessions was critical to catching these mistakes. Finally, in some cases we even found instances where the textbook result was (very slightly) imprecise enough to make the proof difficult to formalize, suggesting a potential feedback loop between textbook exposition and Lean formalization in the future.

We envision that the use of this library in econometrics research, likely by AI agents in collaboration with human researchers, will raise natural opportunities to contribute additional building blocks. For example, our proof of a result from \citet{navjeevan2026} requires new (to \textsc{MetricsLib}) results relating observable data to latent models, which may be relevant more generally for proofs relating to identification arguments in related models. Similarly, our proof of the result from \citet{goldsmithpinkham2024} adds characterizations of the implicit weights used by linear regression in settings with heterogeneous treatment effects. Our hope is that researchers will begin using and building upon the results and expositional tools built here to shift the profession toward Lean formalization while maintaining understanding of, and confidence in, the code supporting that formalization.


\clearpage
\begin{thebibliography}{15}
\providecommand{\natexlab}[1]{#1}
\providecommand{\url}[1]{\texttt{#1}}
\expandafter\ifx\csname urlstyle\endcsname\relax
  \providecommand{\doi}[1]{doi: #1}\else
  \providecommand{\doi}{doi: \begingroup \urlstyle{rm}\Url}\fi

\bibitem[Angrist(1998)]{angrist1998}
Joshua~D. Angrist.
\newblock Estimating the labor market impact of voluntary military service
  using social security data on military applicants.
\newblock \emph{Econometrica}, 66\penalty0 (2):\penalty0 249--288, 1998.
\newblock \doi{10.2307/2998558}.
\newblock URL \url{https://doi.org/10.2307/2998558}.

\bibitem[Bei et~al.(2026)Bei, Ma, Jing, Fu, and Tang]{bei2026}
Xiaohui Bei, Jiajun Ma, Zhan Jing, Hongfei Fu, and Zhihao~Gavin Tang.
\newblock {EconCSLib: A Lean Library for Computational Economics and
  AI-Assisted Research}.
\newblock arXiv preprint arXiv:2606.16144, 2026.
\newblock URL \url{https://arxiv.org/abs/2606.16144}.

\bibitem[Chernozhukov et~al.(2017)Chernozhukov, Chetverikov, Demirer, Duflo,
  Hansen, and Newey]{chernozhukov2017dml}
Victor Chernozhukov, Denis Chetverikov, Mert Demirer, Esther Duflo, Christian
  Hansen, and Whitney Newey.
\newblock Double/debiased/{Neyman} machine learning of treatment effects.
\newblock \emph{American Economic Review}, 107\penalty0 (5):\penalty0 261--265,
  2017.
\newblock \doi{10.1257/aer.p20171038}.
\newblock URL \url{https://doi.org/10.1257/aer.p20171038}.

\bibitem[Chernozhukov et~al.(2018)Chernozhukov, Chetverikov, Demirer, Duflo,
  Hansen, Newey, and Robins]{chernozhukov2018dml}
Victor Chernozhukov, Denis Chetverikov, Mert Demirer, Esther Duflo, Christian
  Hansen, Whitney Newey, and James Robins.
\newblock Double/debiased machine learning for treatment and structural
  parameters.
\newblock \emph{The Econometrics Journal}, 21\penalty0 (1):\penalty0 C1--C68,
  2018.
\newblock \doi{10.1111/ectj.12097}.
\newblock URL \url{https://doi.org/10.1111/ectj.12097}.

\bibitem[de~Moura and Ullrich(2021)]{demoura2021}
Leonardo de~Moura and Sebastian Ullrich.
\newblock The {Lean 4} theorem prover and programming language.
\newblock In \emph{Automated Deduction -- CADE 28}, volume 12699 of
  \emph{Lecture Notes in Computer Science}, pages 625--635. Springer, 2021.
\newblock \doi{10.1007/978-3-030-79876-5_37}.
\newblock URL \url{https://lean-lang.org/papers/lean4.pdf}.

\bibitem[Garg(2026)]{garg2026}
Nikhil Garg.
\newblock {EconCSLib: AI-Assisted Lean Formalization for Economics \&
  Computation research}.
\newblock arXiv preprint arXiv:2606.13306, 2026.
\newblock URL \url{https://arxiv.org/abs/2606.13306}.

\bibitem[Goldsmith-Pinkham et~al.(2024)Goldsmith-Pinkham, Hull, and
  Koles{\'a}r]{goldsmithpinkham2024}
Paul Goldsmith-Pinkham, Peter Hull, and Michal Koles{\'a}r.
\newblock Contamination bias in linear regressions.
\newblock \emph{American Economic Review}, 114\penalty0 (12):\penalty0
  4015--4051, 2024.
\newblock \doi{10.1257/aer.20221116}.
\newblock URL \url{https://doi.org/10.1257/aer.20221116}.

\bibitem[Hansen(2022)]{hansen2022}
Bruce~E. Hansen.
\newblock \emph{Econometrics}.
\newblock Princeton University Press, Princeton, NJ, 2022.
\newblock ISBN 9780691235899.
\newblock URL \url{https://users.ssc.wisc.edu/~behansen/econometrics/home.htm}.

\bibitem[Lal(2024)]{lal2024}
Apoorva Lal.
\newblock {Does Regression Produce Representative Causal Rankings?}
\newblock arXiv preprint arXiv:2411.02675, 2024.
\newblock URL \url{https://arxiv.org/abs/2411.02675}.

\bibitem[Lyu and Li(2026)]{lyu2026}
Yuwei Lyu and Kai Li.
\newblock {Formalizing Scarf, Brouwer, and Nash in Lean}.
\newblock arXiv preprint arXiv:2607.05987, 2026.
\newblock URL \url{https://arxiv.org/abs/2607.05987}.

\bibitem[Navjeevan et~al.(2026)Navjeevan, Pinto, and Santos]{navjeevan2026}
Manu Navjeevan, Rodrigo Pinto, and Andres Santos.
\newblock Identification in instrumental variables models: The central role of
  {Abadie's Kappa}.
\newblock \emph{Econometrica}, 94\penalty0 (4):\penalty0 1095--1133, 2026.
\newblock \doi{10.3982/ECTA23174}.
\newblock URL \url{https://doi.org/10.3982/ECTA23174}.

\bibitem[Rammal et~al.(2026)Rammal, Patel, Gloeckle, Hayat, Kempe, Munos,
  Arnal, and Cabannes]{rammal2026atlas}
Ahmad Rammal, Niket Patel, Fabian Gloeckle, Amaury Hayat, Julia Kempe, Remi
  Munos, Charles Arnal, and Vivien Cabannes.
\newblock {Formalizing Mathematics at Scale}.
\newblock arXiv preprint arXiv:2605.29955, 2026.
\newblock URL \url{https://arxiv.org/abs/2605.29955}.

\bibitem[Tan and Syrgkanis(2026)]{tan2026causalsmith}
Jiyuan Tan and Vasilis Syrgkanis.
\newblock {CausalSmith}: A formally grounded, self-improving agentic framework
  for automated research in causal inference, 2026.
\newblock URL \url{https://arxiv.org/abs/2607.22511}.
\newblock Version 4, September 15, 2026. Introduces the Causalean library.

\bibitem[{The mathlib Community}(2020)]{mathlib2020}
{The mathlib Community}.
\newblock The {L}ean {M}athematical {L}ibrary.
\newblock In \emph{Proceedings of the 9th {ACM} {SIGPLAN} International
  Conference on Certified Programs and Proofs}, CPP 2020, New Orleans, LA, USA,
  January 2020. ACM.
\newblock \doi{10.1145/3372885.3373824}.
\newblock URL \url{https://doi.org/10.1145/3372885.3373824}.

\bibitem[Wang et~al.(2026)Wang, Ma, Ming, Zhang, Yuan, and Wen]{wang2026m2f}
Zichen Wang, Wanli Ma, Zhenyu Ming, Gong Zhang, Kun Yuan, and Zaiwen Wen.
\newblock {M2F: Automated Formalization of Mathematical Literature at Scale}.
\newblock arXiv preprint arXiv:2602.17016, 2026.
\newblock URL \url{https://arxiv.org/abs/2602.17016}.

\end{thebibliography}
\end{document}